\documentclass[letterpaper,journal]{IEEEtran}
\usepackage{amsmath,amssymb,amsfonts}
\usepackage{array,booktabs,multirow,tabularx}
\usepackage{algorithm,algorithmic}
\usepackage{graphicx}
\usepackage{url}
\usepackage{cite}
\usepackage[T1]{fontenc}
\usepackage{newtxmath}
\usepackage{xcolor}
\usepackage{tcolorbox}
\usepackage[hidelinks]{hyperref}

\definecolor{promptborder}{HTML}{587987}
\definecolor{promptheading}{HTML}{D2EFF7}
\newtcolorbox[auto counter]{maintenanceprompt}[1][]{
  title={Prompt~\thetcbcounter. Diagnosis and Repair\hfill Ground Agent},
  colback=black!5,
  colframe=promptborder,
  colbacktitle=promptheading,
  coltitle=black,
  fonttitle=\footnotesize\bfseries,
  fontupper=\footnotesize\ttfamily\raggedright,
  boxrule=.55pt,
  titlerule=.45pt,
  arc=2pt,
  boxsep=0pt,
  left=6pt, right=6pt, top=5pt, bottom=5pt,
  toptitle=3pt, bottomtitle=3pt,
  before skip=6pt, after skip=6pt,
  #1
}

\begin{document}
\title{DistriMend: LLM Agents for Runtime Repair of Distributed Computing Services in Orbit}
\author{Pengcheng Luo, Zenghui Zhang, Genke Yang, and Jian Chu%
\thanks{This work was supported by the National Science and Technology Major Project of China under Grant 2025ZD1602400. \emph{(Corresponding authors: Zenghui Zhang and Genke Yang.)}}%
\thanks{Pengcheng Luo, Zenghui Zhang, Genke Yang, and Jian Chu are with Ningbo Artificial Intelligence Institute, Shanghai Jiao Tong University, Ningbo 315000, China, and also with the School of Automation and Intelligent Sensing, Shanghai Jiao Tong University, Shanghai 200240, China, and the Key Laboratory of System Control and Information Processing, Ministry of Education of China, Shanghai 200240, China (e-mail: luopeng69131@sjtu.edu.cn; zenghui.zhang@sjtu.edu.cn; gkyang@sjtu.edu.cn; chujian@niii.com).}%
\thanks{The source code will be made available at \protect\url{https://github.com/luopeng69131/DistriMend}.}%
}
\maketitle

\begin{abstract}
Orbital computing clusters distribute compute stages and shared services across multiple satellites. A software fault can stall tasks on several spacecraft, and intermittent ground contact limits when the ground can obtain evidence and deliver repairs. Automated runtime repair for these services remains underexplored, particularly when diagnosis, action delivery, and verification must span intermittent contacts. We propose \emph{DistriMend}, a ground--space repair framework that connects a large language model (LLM) agent on the ground to onboard executors through a shared maintenance interface. DistriMend organizes observations by task dependency so the agent can select repairs for delivery within the available contact time. Onboard executors apply received actions according to local state, and task progress guides follow-up repair, helping stalled pipelines resume execution. Across 54 configurations with 8--32 emulated satellites, DistriMend reduces mean cumulative service loss by 66.6\% and mean time to stable recovery by 73.3\% relative to RepairAgent, the strongest of nine baselines. It correctly recovers 53 configurations, compared with 39 for RepairAgent. These results show that DistriMend can improve the continuity of distributed computing services in orbit under intermittent ground contact.
\end{abstract}


\section{Introduction}
\label{sec:introduction}
\subsection{Background and Motivation}
\IEEEPARstart{E}{arth} observation satellites can collect imagery between ground contacts, so raw images can accumulate onboard before a downlink. An object detection query, for example, may return only the locations of objects in a full scene. Producing those results in orbit reduces the volume of raw imagery that needs to be transmitted~\cite{denby2020orbital,erol2026earthsight}. Keeping up with image acquisition requires enough onboard capacity for preprocessing and inference, which can strain the resources of an individual satellite. Project SunCatcher explores pooling capacity across a formation of satellites connected by optical inter-satellite links~\cite{aguera2025suncatcher}. In such a cluster, several spacecraft can process different parts of a single request. The computation stages exchange intermediate data, and shared runtime services coordinate execution and record the final result.

\begin{figure}[!t]
\centering
\includegraphics[width=\columnwidth]{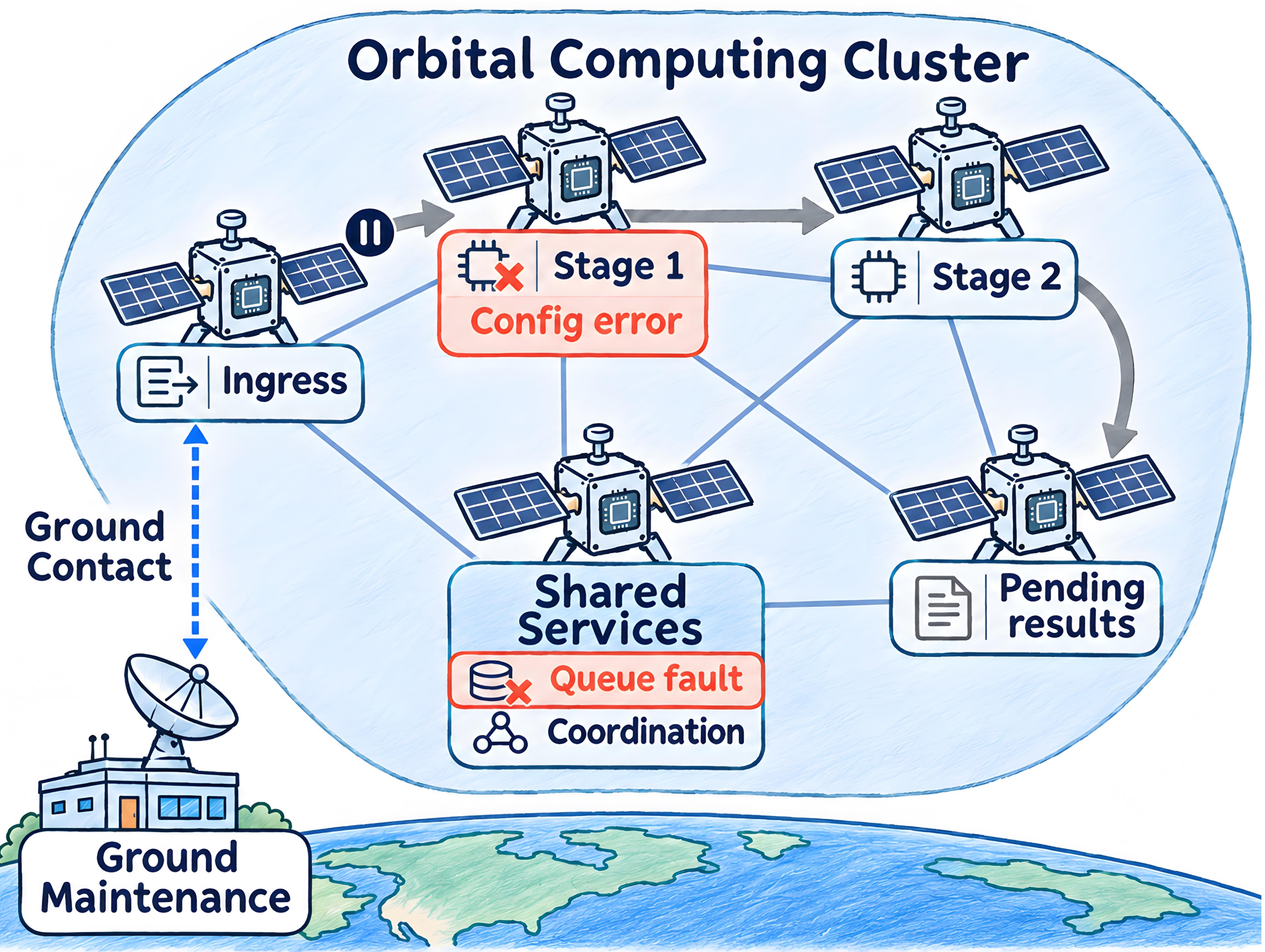}
\caption{Orbital computing cluster with a stage configuration error and a shared queue fault.}
\label{fig:background}
\end{figure}

Consider the image analysis service in Fig.~\ref{fig:background}. An ingress satellite receives requests for a pipeline whose successive compute stages run on other spacecraft. The pipeline relies on a shared queue to dispatch tasks. A configuration error in the first stage leaves a healthy downstream stage waiting for input, and a failure of the shared queue can stall several pipelines at once. The resulting backlog can appear at an ingress even though the faults lie elsewhere in the constellation. Near the end of a ground contact window, there is little time to query the affected components and deliver corrective actions. Delivered actions can continue onboard between passes~\cite{birrane2024dtnma}, and requests continue to arrive. The order and timing of repairs therefore affect how many requests miss their deadlines during recovery.

To decide how to use a short contact window, the ground needs to determine where tasks are blocked and whether earlier repairs have restored progress. Prior work has addressed satellite task failures through primary--backup scheduling~\cite{zhu2015satellitefault} and terrestrial computation failures through checkpointing and replay~\cite{jung2025oneos,zhong2024swift}. STRATUS uses runtime feedback to guide diagnosis and mitigation in terrestrial distributed services~\cite{chen2025stratus}. SateLight shows how to deliver a known software update to a satellite over constrained ground links~\cite{wen2025satelight}. For a live orbital service, observations from one spacecraft may inform a repair on another, and the ground may have to wait for a later pass to observe its effect on task progress. How to automate runtime repair across these contacts and verify recovery from the progress of distributed tasks remains an open question.

Task dependencies give the ground a way to interpret partial observations from several spacecraft. When tasks stall at an ingress, the deployment map identifies the remote compute stages and shared services that can block progress. A tool-using large language model (LLM) agent can revise its diagnosis as new observations arrive~\cite{bouzenia2025repairagent}. Because queries and repairs share a short contact window, the agent must decide when it has enough evidence to act. Linking that evidence to the affected pipelines helps it identify a supported repair that could restore task progress.

\begin{figure}[!t]
\centering
\includegraphics[width=\columnwidth]{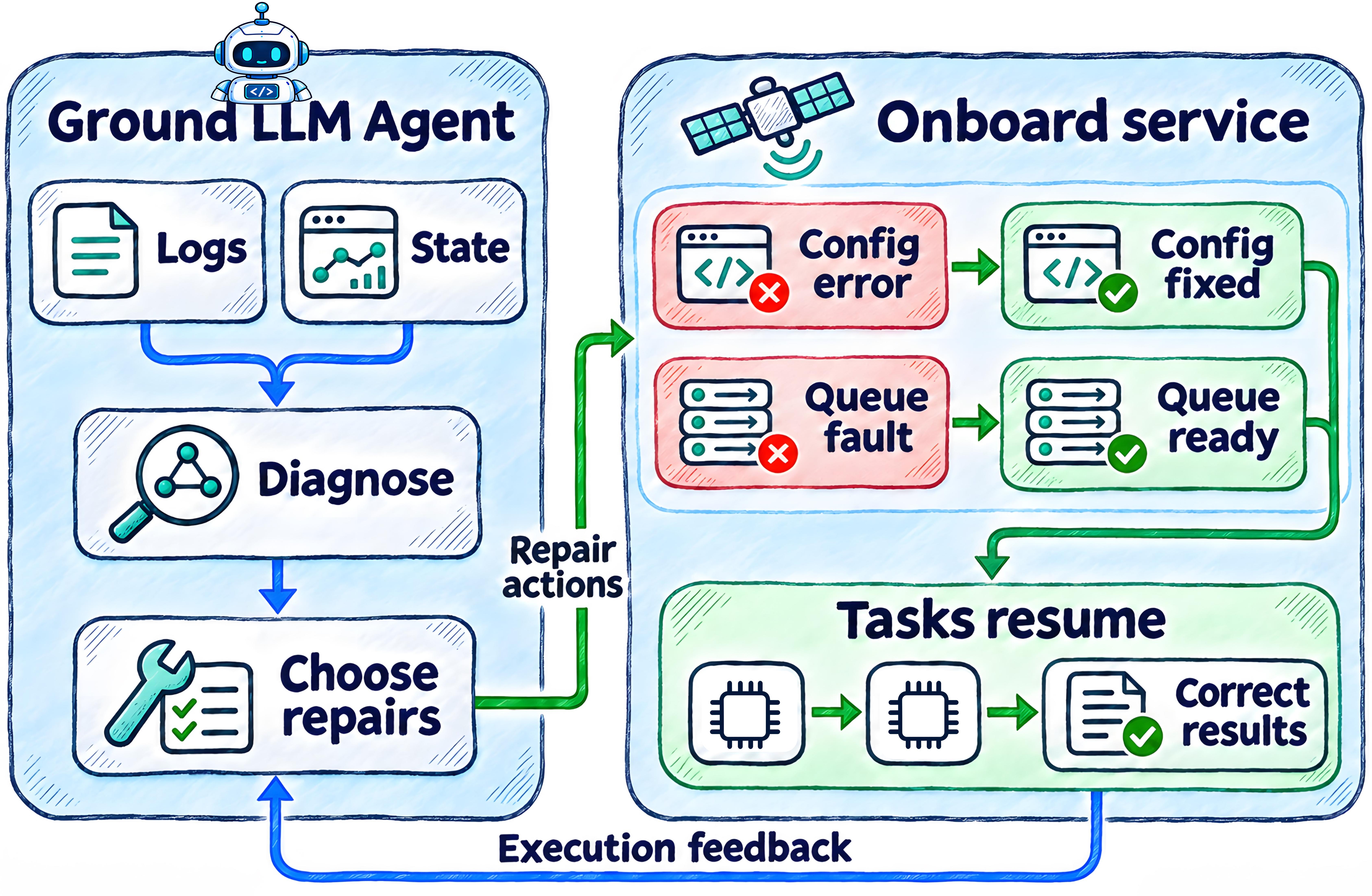}
\caption{Ground-based diagnosis and onboard repair with DistriMend.}
\label{fig:concept}
\end{figure}

We implement this strategy in \emph{DistriMend}, a ground--space framework for runtime repair of distributed computing services in satellite constellations. A shared maintenance interface relays actions from the ground agent to onboard executors and returns feedback. The agent issues corrective actions one at a time. Each onboard executor handles a delivered action according to the target's current state and available resources. Execution receipts report the outcome of individual actions, and task progress at each ingress shows which pipelines still need attention. As Fig.~\ref{fig:concept} illustrates, correcting the stage configuration and restoring queue dispatch allow the affected pipeline to process requests again and commit correct results.

\subsection{Contributions}
\begin{itemize}
\item We formulate runtime repair for distributed computing services in satellite constellations as an online decision problem. The model links faults in compute stages and shared services to dependent task outcomes and sets the objective of minimizing cumulative service loss under intermittent ground contact and onboard resource constraints.
\item We develop DistriMend, a ground--space framework for automated repair. Its ground-based LLM agent uses evidence grouped by task dependency and the remaining contact time to select repairs for delivery. A shared maintenance interface connects the agent to onboard executors, and checks of task progress guide follow-up repairs on paths that remain blocked.
\item We implement a real-time emulator that runs distributed workloads on 8--32 logical satellites, with contact windows computed from satellite orbits and ground-station locations. Against nine baselines on 54 configurations, DistriMend achieves the lowest mean cumulative service loss (4.08\%) and shortest mean time to stable recovery (29.94~s), with 53 correct recoveries.
\end{itemize}

\subsection{Organization}
Section~\ref{sec:related} reviews orbital computing and automated repair of distributed services. Section~\ref{sec:model} formulates the runtime service recovery problem, and Section~\ref{sec:method} presents the DistriMend framework. Section~\ref{sec:evaluation} describes the emulation environment and evaluates recovery performance. Section~\ref{sec:conclusion} concludes the paper.

\section{Related Work}
\label{sec:related}
Distributed computing services in orbit depend on components hosted across multiple spacecraft. Work on orbital computing shows how this arrangement sustains task execution and where disruptions can arise. Research on automated repair then examines how to identify the affected components and restore the services that depend on them.

\subsection{Orbital Distributed Computing and Service Continuity}
Processing data before downlink can reduce the communication demands of satellite applications. Denby and Lucia explored this opportunity by treating a nanosatellite constellation as a computing system~\cite{denby2020orbital}. Subsequent work studied timely query processing for streaming analytics and frequent Earth observation when the required data are distributed across satellites~\cite{xu2024satelliteanalytics,xu2026orbitalqueries}. EarthSight divides the work of answering Earth observation requests between query planning on the ground and inference in orbit~\cite{erol2026earthsight}. At the infrastructure level, Google's Project SunCatcher studies how a close satellite formation with optical inter-satellite links could support a compute cluster~\cite{aguera2025suncatcher}. Once a service relies on computation and coordination at multiple sites, a disruption at one site can interrupt tasks running elsewhere.

Existing reliability mechanisms protect specific parts of this arrangement. TargetFuse+ protects inference against single-event upsets~\cite{zhang2026targetfuse}, while SateLight uses differential transfer and onboard reconstruction to deliver application updates over limited ground links and recover from failures during an update~\cite{wen2025satelight}. At the service level, a failed shared queue can leave healthy compute stages idle and interrupt several pipelines. The impact of a repair therefore depends on which pipelines can resume once a component becomes available.

In a constellation, the pace of that recovery also depends on when corrective actions can be delivered from the ground. The Delay-Tolerant Networking Management Architecture supports asynchronous communication and local execution under disrupted connectivity, so actions already delivered can proceed between contacts~\cite{birrane2024dtnma}. As tasks continue to arrive, the timing of contact and the order in which dependencies recover jointly shape cumulative service loss. For automated maintenance, this raises the question of which components to inspect and which repairs to deliver when contact becomes available.

\subsection{Automated Diagnosis and Repair of Distributed Services}
Deciding what to repair starts with tracing symptoms to their source and understanding which services depend on the affected components. Eadro combines multiple sources of telemetry to detect and localize microservice anomalies~\cite{lee2023eadro}, and BARO ranks likely root causes using changes in multivariate telemetry~\cite{pham2024baro}. The effects of an intervention can also extend across components. Phoenix preserves critical functionality through coordinated degradation during resource shortages~\cite{agrawal2025phoenix}, and PILOT simulates recovery actions within a running system to assess their cross-component effects before they are applied~\cite{li2026pilot}. Fault localization and the likely effect on dependent services together provide a basis for selecting a corrective action.

Automated software repair workflows use diagnostic evidence to develop and test candidate fixes. Agentless separates localization, patch generation, and validation~\cite{xia2025agentless}. RepairAgent guides tool use according to the current repair state~\cite{bouzenia2025repairagent}, and SWE-Search explores alternative repair trajectories~\cite{antoniades2025swesearch}. DDBench extends evaluation to distributed-system bugs and examines how additional diagnostic context affects repair success~\cite{yan2026ddbench}. These workflows organize evidence and validation around the reported defect. For a live service, validation also means observing when affected requests begin to complete again.

Cloud operations research brings this service-level feedback into the repair workflow. AIOpsLab and ITBench provide environments for observing faults, applying corrective actions, and evaluating the resulting system state~\cite{chen2025aiopslab,jha2025itbench}. STRATUS coordinates detection, diagnosis, and mitigation through a state machine and uses rollback to support iterative repair~\cite{chen2025stratus}. In these workflows, observing the effect of one action helps determine the next, making the timing of feedback part of the repair process.

For satellite operators, opportunities to obtain that feedback depend on ground contact. Campanelli and Hiebl demonstrated how an LLM agent can interpret spacecraft telemetry and assist operators in issuing commands in a simulated satellite fault scenario~\cite{campanelli2025satops}. For a distributed computing service, the ground may need observations from several spacecraft and may have to wait for a later pass to see whether the repair restored task progress. How to coordinate evidence collection, repair delivery, and service verification across those passes remains an open question for distributed workloads that continue to receive tasks during recovery.

\section{Runtime Service Recovery Model}
\label{sec:model}
Tasks continue to arrive after a fault in a satellite computing constellation. Which tasks are affected depends on how onboard components work together. How quickly they recover depends on when the ground can obtain observations and deliver corrective actions, and on the resources available to execute those actions. We model these interactions and formulate an online recovery objective based on cumulative service loss.

\subsection{Cross-Satellite Computing Services and Fault Impact}
\label{sec:service-dependencies}
In cross-satellite inference, one spacecraft can receive a request while others execute successive parts of the model. A shared queue that stops dispatching tasks can leave healthy compute workers idle across several pipelines. The impact of a fault follows from the role of the affected component and the tasks that depend on it.

We represent the cluster as an inter-satellite network \(G_{\mathrm{isl}}=(\mathcal V,\mathcal E)\), where \(\mathcal V\) is the set of satellites and \(\mathcal E\) is the set of inter-satellite links. Let \(\mathcal P\) be the set of service pipelines. Each pipeline \(p\in\mathcal P\) receives tasks at its ingress node \(n_p\) and invokes its compute stages according to their execution dependencies, which may be sequential or branched. The set \(\mathcal D(p)\) comprises the components required by \(p\), including its compute stages and the services that dispatch tasks, coordinate execution, and maintain result state. The deployment map specifies which satellite hosts each instance. A repair can rebind a stage to a replica on another satellite.

Task \(i\) is specified by its pipeline \(p_i\), arrival time \(\tau_i\), relative deadline \(d_i\), and compute input. The task executes along that pipeline and commits when its result is written to persistent storage. A stage fault can stall tasks that use the stage or cause them to miss their deadlines. A fault in a shared component \(c\) can affect every pipeline in \(\{p\in\mathcal P\mid c\in\mathcal D(p)\}\).

Several components can block the same pipeline. If the queue stops dispatching and the coordination service is also unavailable, restoring coordination removes one blocker. The pipeline can resume once the queue also recovers. Service recovery therefore depends on both the affected components and when repairs for them can reach the cluster.

\subsection{Intermittent Ground Contact and Onboard Resources}
\label{sec:ground-contact}
When the cluster moves out of view of the ground station, the satellites can still communicate and process tasks. Maintenance actions already delivered can proceed onboard, while new queries and actions wait for the next contact. How far a repair progresses depends on the contact time available for delivery and the resources available for execution.

We set \(t=0\) at the time of the fault. The ground accesses the cluster through a designated gateway. The known contact schedule is \(\mathcal W_g=\{[s_k,e_k)\}_k\), where \(s_k\) and \(e_k\) are the start and end of the \(k\)th contact window. The availability indicator \(\gamma(t)\) equals one within a contact window and zero otherwise. Let \(B_g^b(t)\) be the effective transfer rate in direction \(b\), either uplink or downlink. The volume \(M_g^b(I)\) of maintenance traffic actually transferred in that direction over interval \(I\) satisfies
\begin{equation}
M_g^b(I)\leq \int_I \gamma(t) B_g^b(t)\,\mathrm{d}t.
\label{eq:ground-contact-budget}
\end{equation}

Queries and repair actions consume uplink capacity. Observations and execution receipts consume downlink capacity. An action delivered before the window closes may continue executing after disconnection. If a receipt is still pending when contact ends, the ground can confirm the outcome during a subsequent contact.

Inter-satellite links carry both service and maintenance traffic. Each satellite also has limited compute, memory, and spare execution slots. Starting a replacement replica on another satellite, for example, requires a free slot on the target satellite and transfer of the required software and runtime data over the inter-satellite network. Onboard resources thus determine which delivered actions can execute under the current conditions.

\subsection{Maintenance Decisions from Available Observations}
\label{sec:maintenance-decisions}
A report of a failed process describes its state at the time of sampling. By the time the report reaches the ground, the process may have restarted and downstream tasks may still be waiting for other components. The ground uses the evidence it has received to decide whether to query, deliver a repair, or wait for feedback or another contact.

Let \(X(t)\) denote the onboard state, including stage readiness, the state of shared services, queued tasks, and committed results. The information \(\mathcal I_t\) available to the ground consists of the public deployment map, the known contact schedule, past maintenance decisions, and the observations and receipts received by time \(t\). Onboard observations enter \(\mathcal I_t\) upon receipt on the ground. At each decision time, an online maintenance policy \(\pi\) selects
\begin{equation}
a_t=\pi(\mathcal I_t).
\label{eq:maintenance-policy}
\end{equation}

The decision \(a_t\) may be a query, a repair action, or a decision to wait. A repair action specifies the target component, operation, and parameters. Examples include correcting a configuration, restoring replica state, and rebinding a compute stage to another worker replica. The ground delivers actions during contact, and the onboard executor processes them according to the actual state and available resources. Maintenance and task execution advance on the same timeline. Observations and receipts update \(\mathcal I_t\), and subsequent task execution and commits determine the effect on service.

\subsection{Cumulative Service Loss and Recovery Objective}
\label{sec:objective}
\begin{figure}[!t]
\centering
\includegraphics[width=\columnwidth]{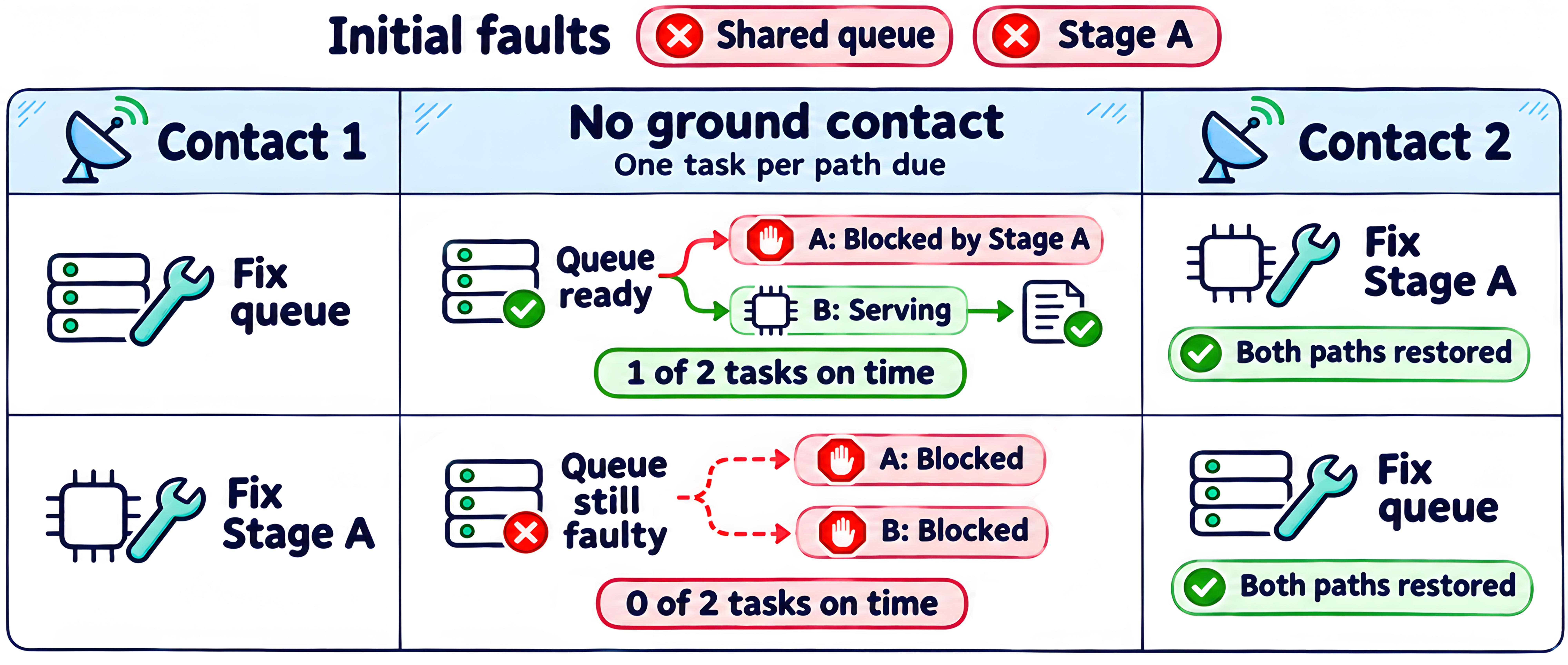}
\caption{Effect of repair order on on-time task completion under intermittent ground contact.}
\label{fig:repair-order}
\end{figure}

As tasks continue to arrive, repair order determines which pipelines can resume first and how many tasks meet their deadlines. In Fig.~\ref{fig:repair-order}, two pipelines share a faulty queue, and the compute stage of pipeline A is also faulty. Both repair orders face the same contact windows and task sequence. Each order completes one repair per window, and one task per pipeline falls due during disconnection. Repairing the queue first lets the task on pipeline B commit on time during the gap. Repairing stage A first leaves both pipelines blocked by the queue. Both orders restore both pipelines after the second contact. They yield one and zero on-time commits during the gap, respectively.

Tasks that miss their deadlines still count toward service loss after the service recovers. Let \(H\) be the evaluation horizon measured from the fault and let \(\mathcal T_H=\{i:0\leq\tau_i<H\}\) be the set of external tasks arriving within it. Under policy \(\pi\), let \(g_i^\pi=1\) if task \(i\) produces exactly one persistent commit with a correct result no later than \(\tau_i+d_i\), and \(g_i^\pi=0\) otherwise. For \(\lvert\mathcal T_H\rvert>0\), cumulative service loss is the percentage of tasks that fail this criterion,
\begin{equation}
L_\pi(H)=100\,\frac{\sum_{i\in\mathcal T_H}(1-g_i^\pi)}{\lvert\mathcal T_H\rvert}\quad(\%).
\label{eq:service-loss}
\end{equation}

Missing, incorrect, late, and duplicate commits all count toward loss. Each external task counts once and is evaluated against its own deadline, including tasks that arrive near the end of the horizon. Longer disruptions or faults that block more pipelines can therefore increase cumulative service loss.

Let \(\Pi_{\mathrm{adm}}\) be the set of online policies that base their decisions on \(\mathcal I_t\) and satisfy the contact, resource, and execution constraints. For a given configuration, the recovery objective is
\begin{equation}
\min_{\pi\in\Pi_{\mathrm{adm}}} L_\pi(H).
\label{eq:recovery-objective}
\end{equation}

This objective connects the scope and timing of maintenance actions to task outcomes. The ground must use received evidence to locate blocked pipelines and use the available contacts to deliver actions that restore their progress.

\section{The DistriMend Framework}
\label{sec:method}
When a cross-satellite service stalls, the ingress where symptoms first appear identifies an affected pipeline. The fault may lie in a compute stage on another spacecraft or in a service shared by several pipelines. DistriMend uses task dependencies to relate observations across satellites. The ground agent uses this evidence to select corrective actions within limited contact windows and checks their effect on the progress of onboard tasks.

\subsection{Framework Overview}
\label{sec:framework}
\begin{figure*}[!t]
\centering
\includegraphics[width=0.75\textwidth]{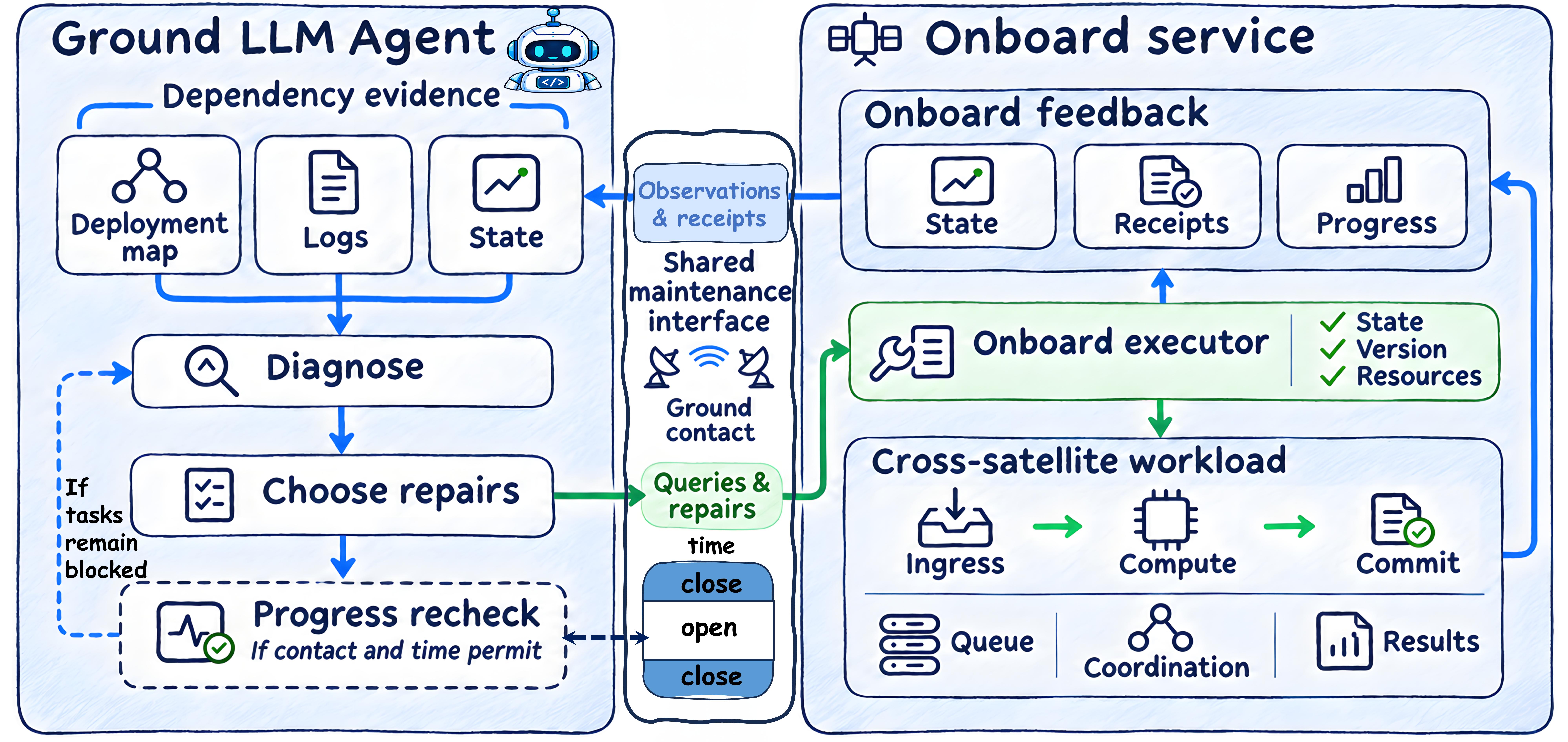}
\caption{DistriMend framework for ground diagnosis and onboard recovery under intermittent contact.}
\label{fig:framework}
\end{figure*}

The ground agent examines observations from multiple satellites to identify components that need attention. The onboard executor handles each delivered action under the conditions at the target. Fig.~\ref{fig:framework} shows how a shared maintenance interface connects the two. During ground contact, the agent sends queries and repair actions and uses returned feedback to update its decisions.

Diagnosis begins with symptoms at a service ingress. Logs and runtime state show where tasks encounter problems, and the deployment map identifies the compute stages and shared services that the affected pipeline uses. DistriMend groups observations from different satellites by pipeline so the agent can decide which components require further inspection and which repairs the available evidence supports. With limited contact time, the agent can prioritize an action that restores progress on its own.

The green path in Fig.~\ref{fig:framework} carries the selected operations through the shared maintenance interface to the onboard executor. Queries return observations about components. For repairs, the executor checks the target's current state, version, and available resources before applying the action. The contact window governs when operations and feedback can cross the ground link. After contact ends, the ground must wait for another window to send new operations, and actions already delivered can continue onboard.

The onboard executor produces an execution receipt for each operation, and the cross-satellite workload provides task progress. Both forms of feedback travel back to the ground along the blue path. Receipts indicate the outcome of individual operations, and task progress shows whether the affected pipelines are committing results again. Even after a shared queue resumes dispatch, for example, a pipeline can remain blocked by a faulty compute stage. After the initial repairs, the framework checks recent progress at each ingress when contact and the repair time budget permit. If any pipeline is still blocked, the dashed path in Fig.~\ref{fig:framework} returns its observations to the agent for further investigation and repair.

\subsection{Dependency-Guided Evidence Organization}
\label{sec:dependency-evidence}
When an ingress reports a failed call, the relevant process or configuration may reside on another satellite. DistriMend follows the execution path from the ingress to identify the compute stages and shared services to inspect. Grouping the returned observations by pipeline lets the agent see which components are implicated and what information is still missing.

The ground first queries the latest state at each ingress through the shared maintenance interface and combines it with earlier node observations to determine what to inspect. Let \(\mathcal R\) be the set of stage roles in the deployment and \(e_{nr}(t)\) the latest count of call errors targeting role \(r\) that the ground has received from node \(n\) by time \(t\). Let \(\mathcal R_t^{\mathrm{unready}}\) contain deployed roles whose processes have stopped or whose applications are not ready according to available observations. The roles whose configurations require inspection are
\begin{equation}
\mathcal R_t^{\mathrm{inspect}}
=\{r\in\mathcal R\mid \exists n,\ e_{nr}(t)>0\}
\cup\mathcal R_t^{\mathrm{unready}}.
\label{eq:evidence-inspection}
\end{equation}

\begin{figure}[!t]
\centering
\includegraphics[width=\columnwidth]{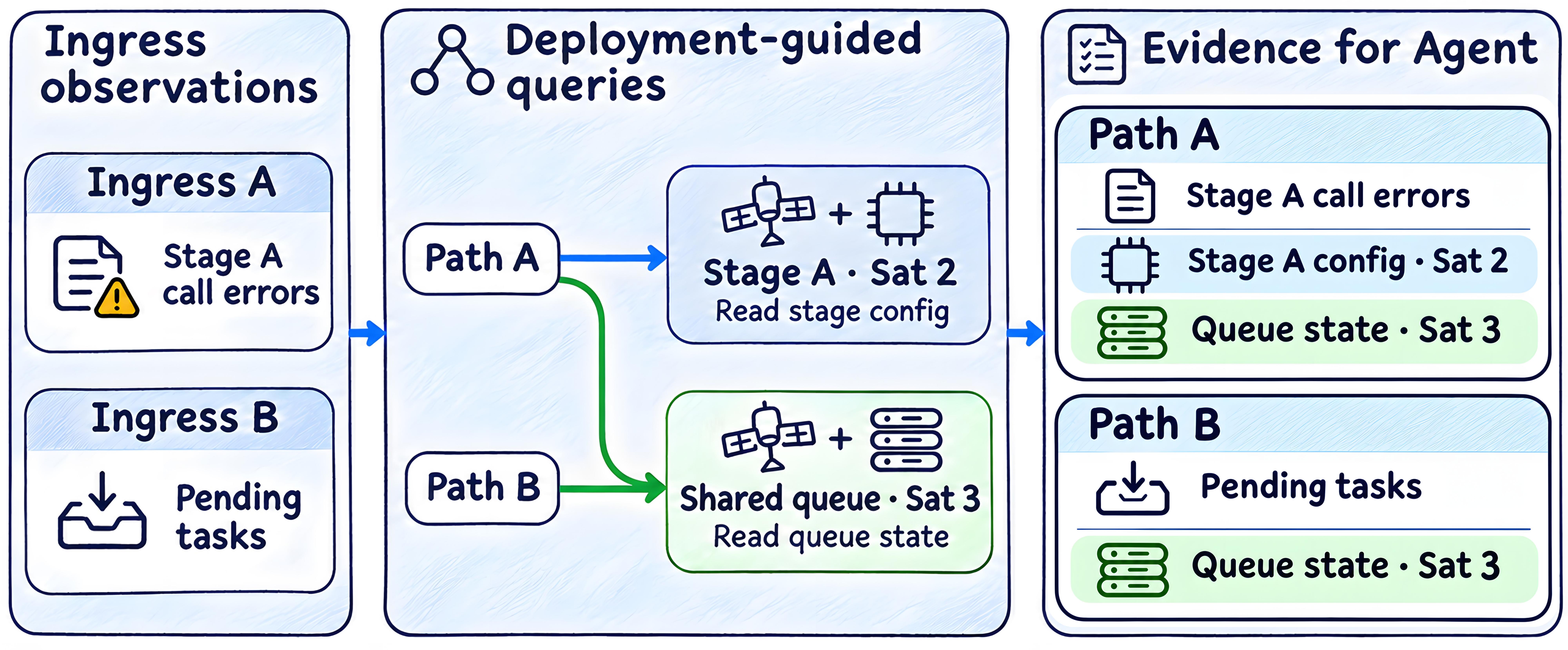}
\caption{Dependency-guided evidence collection and grouping for two service paths.}
\label{fig:dependency-evidence}
\end{figure}

DistriMend uses the deployment map to locate these roles and read their configurations. It also queries the state of any shared queues or result replicas on which the pipelines depend. These queries consume the contact capacity described in Section~\ref{sec:ground-contact}. In Fig.~\ref{fig:dependency-evidence}, ingress A reports call errors targeting stage A, so the framework reads the stage configuration from satellite~2. It also queries the queue on satellite~3 because both pipelines rely on it.

The same dependencies determine where the returned observations belong. In the example, the configuration of stage A and the call errors from ingress A are grouped under pipeline A. The pending tasks at ingress B are recorded under pipeline B. Both pipelines include the same observation of the shared queue. Let \(\mathcal O_t(p)\) be the observations relevant to pipeline \(p\) that the ground has received by time \(t\). The resulting evidence view is
\begin{equation}
\mathcal E_t^{\mathrm{dep}}=
\{(p,n_p,\mathcal D(p),\mathcal O_t(p))\mid p\in\mathcal P\},
\label{eq:dependency-evidence}
\end{equation}
where \(n_p\) is the ingress and \(\mathcal D(p)\) gives its required stages and shared services. The view covers all deployed ingresses and retains the source of each observation. Results of outstanding queries remain unknown. The agent can thus link a failed call to the configuration of its target and check which other pipelines depend on the same component.

\begin{algorithm}[!t]
\caption{DistriMend recovery procedure}
\label{alg:distrimend-recovery}
\renewcommand{\algorithmicrequire}{\textbf{Input:}}
\renewcommand{\algorithmicensure}{\textbf{Output:}}
\begin{algorithmic}[1]
\REQUIRE Deployment map, received observations, ground contact schedule, and repair time budget.
\STATE Query ingress status and identify \(\mathcal R_t^{\mathrm{inspect}}\) using \eqref{eq:evidence-inspection}.
\STATE Query the selected roles and shared services. Build \(\mathcal E_t^{\mathrm{dep}}\) using \eqref{eq:dependency-evidence}.
\WHILE{the initial repair phase is active and time remains}
    \STATE Select \(a_t\) from the available evidence and contact schedule.
    \IF{\(\gamma(t)=1\) and \(a_t\in\mathcal A_{\mathrm{on}}(z_t)\)}
        \STATE Send \(a_t\) through the maintenance interface for onboard execution.
    \ENDIF
    \STATE Update the evidence and diagnosis as feedback arrives.
\ENDWHILE
\IF{contact and time permit a progress recheck}
    \STATE Sample task counters at each ingress and flag those with \(u_n=1\) using \eqref{eq:progress-recheck}.
    \IF{any ingress is flagged and time remains}
        \STATE Use counter changes and stage calls at flagged ingresses to guide follow-up repair.
        \STATE Recheck progress if contact and time permit.
    \ENDIF
\ENDIF
\ENSURE Received execution receipts and ingress progress checks.
\end{algorithmic}
\end{algorithm}

\subsection{Feedback-Guided Diagnosis and Onboard Execution}
\label{sec:diagnosis-execution}
The ground agent uses the dependency evidence view to decide which components to inspect first and which repairs it can deliver. As receipts and observations become available, the agent uses them to select the next operation. This lets it carry out dependent actions in an order consistent with the current state of the system.

The agent tests fault hypotheses against the collected evidence and common operating rules and plans its next action within the time remaining in the contact window. The diagnostic workflow builds on RepairAgent's hypothesis management and finite-state control~\cite{bouzenia2025repairagent}. It moves among evidence collection, hypothesis revision, repair attempts, and verification.

Let \(z_t\) be the current diagnostic state and \(z_{\mathrm{try}}\) the state in which the agent attempts a repair. Let \(\mathcal A_{\mathrm{read}}\) and \(\mathcal A_{\mathrm{fix}}\) be the sets of read-only onboard queries and operations that change onboard state, respectively. The set of onboard calls permitted in state \(z_t\) is
\begin{equation}
\mathcal A_{\mathrm{on}}(z_t)=
\begin{cases}
\mathcal A_{\mathrm{read}}\cup\mathcal A_{\mathrm{fix}}, & z_t=z_{\mathrm{try}},\\
\mathcal A_{\mathrm{read}}, & \text{otherwise}.
\end{cases}
\label{eq:permitted-onboard-calls}
\end{equation}

DistriMend provides the agent with the evidence view, contact schedule, and tool feedback received so far. Prompt~\ref{prompt:ground-repair} reproduces selected instructions for acting on this information within each contact window.

\begin{maintenanceprompt}[label=prompt:ground-repair]
\setlength{\parskip}{2pt}
Prioritize a supported, independently useful correction BEFORE the next contact ends.

Use maintenance primitives individually from the ground, checking received conditions and deciding each next action after its observation.

Every currently blocked or suspicious origin needs either a justified repair or an explicit unresolved status.

Use the already acquired contract evidence instead of repeating those queries.

Check whether progress resumes at each affected origin before finishing.
\end{maintenanceprompt}

Each action selected on the ground specifies a target node, an operation, and its parameters. The shared maintenance interface delivers the actions one at a time. The onboard executor handles an operation subject to its state, version, and resource requirements. For example, switching to a replacement worker requires the corresponding resources and a replica that is ready to serve the current stage. For independent faults, the agent can deliver a supported repair as soon as the evidence warrants it. For actions that depend on earlier steps, the agent uses execution receipts to check the outcome before selecting the next operation.

An action delivered before contact ends can continue executing onboard. If its receipt has yet to reach the ground, the agent can query the component again during a later contact to check the outcome. This provides evidence about the repaired component, which the ground can combine with task progress to assess end-to-end recovery.

\subsection{Service Progress Recheck and Follow-Up Repair}
\label{sec:service-recheck}
After a component recovers, a task may still be blocked elsewhere in the same pipeline. Once the initial repairs are complete, DistriMend uses the remaining ground contact time and the repair time budget to decide whether to recheck recent task progress at the ingresses. The recheck identifies pipelines whose tasks are stalled or whose commit progress is insufficient.

For an ingress \(n\) with at least two received samples, let \(\Delta A_n\), \(\Delta C_n\), and \(\Delta E_n\) be the changes in task arrivals, commits, and errors between the first and last samples. When new tasks arrive, the framework flags an ingress if there is no increase in commits, or if errors increase and commits advance by less than a fraction \(\eta\) of the number of arrivals. The indicator for follow-up is
\begin{equation}
\begin{aligned}
u_n={}&\mathbf{1}\bigl[\Delta A_n>0\land\bigl(\Delta C_n\leq 0\\
&{}\lor(\Delta E_n>0\land \Delta C_n<\eta\,\Delta A_n)\bigr)\bigr].
\end{aligned}
\label{eq:progress-recheck}
\end{equation}

If an ingress is flagged and time remains, DistriMend gives the agent the changes in its counters, the associated pipeline, and the relevant stage calls. The agent queries missing evidence and uses the shared maintenance interface to address the remaining blockage. The framework can recheck progress after the follow-up actions if time and contact still permit. This online check uses the feedback available to the agent. The independent checks in Section~\ref{sec:metrics} determine whether service recovery is complete.

Algorithm~\ref{alg:distrimend-recovery} shows how DistriMend selects evidence, gates action delivery, and uses ingress progress to determine the scope of follow-up repair.

\section{Evaluation}
\label{sec:evaluation}

\subsection{Experimental Setup}
\label{sec:setup}
Evaluating runtime repair requires observing when the ground can obtain evidence and deliver actions, and how the affected tasks progress as those actions take effect. We model the cluster as a close formation of optically interconnected satellites~\cite{aguera2025suncatcher} and distribute compute stages and shared services across its nodes. The emulator runs the distributed software in containers subject to link constraints and uses orbital geometry to determine when ground contact is available~\cite{lai2023starrynet,pfandzelter2022celestial}. Task execution and ground maintenance advance on the same timeline, making it possible to observe which tasks meet their deadlines as the affected dependencies recover. We compare cumulative service loss with faults and task arrivals held fixed across methods.

\subsubsection{Constellation Emulation and Workloads}
\label{sec:workloads}
The environment represents a cluster of closely spaced computing satellites. Each logical satellite runs in a separate Linux container, and compute stages and shared services are distributed across the containers. Inter-satellite links form a fixed multihop topology of degree four, with propagation delays derived from inter-satellite distances. Workload traffic and maintenance traffic between satellites share the same constrained network. Ground maintenance enters through a single gateway. The ground-to-satellite link (GSL) carries queries and repairs during visibility windows. During disconnection, the ground can continue analyzing evidence already received, and onboard tasks and operations already in progress can continue.

Following direct-to-ground operations in low Earth orbit, we compute ground contact windows from a circular design orbit and the published coordinates of six European Space Agency (ESA) ground stations~\cite{nasa_ground_operations,esa_ground_stations}. Table~\ref{tab:orbital-settings} summarizes the orbital, link, and contact settings. The main experiments use the same geometric pass and place the fault in one of three conditions. Early contact provides most of the window for maintenance. Late contact leaves only a short opportunity before the window closes. In the contact gap, new observations and actions must wait for the next window.

\begin{table}[!t]
\caption{Orbital, network, and contact settings.}
\label{tab:orbital-settings}
\centering
\normalsize
\setlength{\tabcolsep}{4pt}
\renewcommand{\arraystretch}{1.12}
\begin{tabularx}{\columnwidth}{@{}>{\raggedright\arraybackslash}p{.37\columnwidth}>{\raggedright\arraybackslash}X@{}}
\toprule
\textbf{Parameter} & \textbf{Setting} \\
\midrule
\multicolumn{2}{@{}l@{}}{\textbf{Orbital geometry}} \\
\addlinespace[1pt]
Circular orbit & 650~km altitude, \(97.98^\circ\) inclination \\
Ground stations & 6 ESA station locations \\
Minimum elevation & \(20^\circ\) \\
\addlinespace[4pt]
\multicolumn{2}{@{}l@{}}{\textbf{Network and maintenance access}} \\
\addlinespace[1pt]
Inter-satellite topology & Fixed multihop topology, degree 4 \\
Inter-satellite delay & Geometric distance / speed of light \\
Inter-satellite bandwidth & 1~Gb/s per directed link \\
Ground maintenance path & Single ingress, 10~Mb/s per direction \\
\addlinespace[4pt]
\multicolumn{2}{@{}l@{}}{\textbf{Contact and fault timing}} \\
\addlinespace[1pt]
Selected pass & 242~s of geometric visibility \\
Early contact & 15~s after opening (227~s remaining) \\
Late contact & 30~s of contact remaining \\
Contact gap & 30~s before the next opening \\
\bottomrule
\end{tabularx}
\end{table}

The evaluation uses 8, 16, and 32 logical satellites. We scale the cluster in four-satellite compute cells, each running two three-stage pipelines. Table~\ref{tab:workload-settings} gives the node quotas and the workload at each scale. Workload W1 partitions fixed-weight Transformer inference into stages hosted on different satellites. Workload W2 divides the input into shards, processes them in parallel, and aggregates the results before committing. Both workloads use 72 inputs selected from the public Vehicles in the Middle East (VME) satellite imagery dataset~\cite{alemadi2024vme} and converted to \(64\times64\) grayscale tensors. Tasks continue to arrive at a fraction of the healthy service's calibrated rate, defined as the highest tested rate that meets the correctness and deadline requirements. Outputs are checked against independently generated reference results.

\begin{table}[!t]
\caption{Constellation scale and computing workloads.}
\label{tab:workload-settings}
\centering
\normalsize
\setlength{\tabcolsep}{4pt}
\renewcommand{\arraystretch}{1.12}
\begin{tabularx}{\columnwidth}{@{}>{\raggedright\arraybackslash}X*{3}{>{\centering\arraybackslash}p{0.15\columnwidth}}@{}}
\toprule
\multirow{2}{*}{\textbf{Scale-dependent settings}} &
  \multicolumn{3}{c@{}}{\textbf{Logical satellites}} \\
\cmidrule(l){2-4}
 & \textbf{8} & \textbf{16} & \textbf{32} \\
\midrule
Compute cells & 2 & 4 & 8 \\
Distributed pipelines & 4 & 8 & 16 \\
Active stage workers & 12 & 24 & 48 \\
Default spare worker slots & 2 & 4 & 8 \\
Main configurations & 18 & 18 & 18 \\
\midrule
\multicolumn{4}{@{}l@{}}{\textbf{Shared settings}} \\
\addlinespace[1pt]
Logical satellite resources &
  \multicolumn{3}{>{\raggedright\arraybackslash}p{\dimexpr.45\columnwidth+4\tabcolsep\relax}@{}}{0.5 CPU cores and 4~GiB per container} \\
Computing cell &
  \multicolumn{3}{>{\raggedright\arraybackslash}p{\dimexpr.45\columnwidth+4\tabcolsep\relax}@{}}{Four satellites, two three-stage pipelines} \\
Nominal offered load &
  \multicolumn{3}{>{\raggedright\arraybackslash}p{\dimexpr.45\columnwidth+4\tabcolsep\relax}@{}}{55\% of the calibrated healthy rate} \\
Task deadline &
  \multicolumn{3}{>{\raggedright\arraybackslash}p{\dimexpr.45\columnwidth+4\tabcolsep\relax}@{}}{10~s from arrival} \\
\bottomrule
\end{tabularx}
\end{table}

\subsubsection{Distributed Service Faults}
\label{sec:fault-scenarios}
Tasks depend on local stage execution and on shared queues, coordination services, and result state. To vary the scope of the disruption, we evaluate local faults, combinations of local and shared faults, and simultaneous faults in two shared dependencies. Each scenario has two fault instances that can be addressed independently. The NATS queue and Kvrocks result-state faults adapt public DDBench cases to online computing pipelines~\cite{yan2026ddbench}. The coordination fault follows the documented behavior of etcd when a majority is unavailable~\cite{etcd_failures_v36}. Faults within the computing pipeline include local execution entry-point misconfigurations and PyTorch checkpoint loading failures.

Table~\ref{tab:fault-scenarios} lists the six scenarios and their effects on execution or result commits. We validate each scenario under healthy, faulty, and fully repaired conditions and restore components individually to check the effects of shared dependencies. In S6, for example, tasks that depend on the faulty queue remain blocked after coordination is restored. The evaluation therefore judges service recovery by whether tasks commit correct results on time and exactly once. Crossing the six fault scenarios with three constellation sizes and three contact timings yields 54 main configurations.

\begin{table}[!t]
\caption{Fault scenarios and service impact.}
\label{tab:fault-scenarios}
\centering
\normalsize
\setlength{\tabcolsep}{4pt}
\renewcommand{\arraystretch}{1.15}
\renewcommand{\tabularxcolumn}[1]{m{#1}}
\begin{tabularx}{\columnwidth}{@{}c
  >{\raggedright\arraybackslash}m{.42\columnwidth}
  >{\raggedright\arraybackslash}X@{}}
\toprule
\textbf{ID} & \textbf{Fault combination} & \textbf{Service impact} \\
\midrule
\multicolumn{3}{@{}l@{}}{\textbf{Local faults}} \\
\addlinespace[1pt]
S1 & Two local entry faults & Two task partitions fail independently \\
\addlinespace[4pt]
\multicolumn{3}{@{}l@{}}{\textbf{Shared and local faults}} \\
\addlinespace[1pt]
S2 & NATS delivery failure\newline + local entry fault & Affected tasks stall at dispatch or execution \\
S3 & etcd quorum loss\newline + local entry fault & Coordination-dependent tasks stall \\
S4 & Stale Kvrocks result state\newline + local entry fault & Affected results cannot be committed correctly \\
S5 & Checkpoint load failure\newline + local entry fault & Affected stages cannot resume \\
\addlinespace[4pt]
\multicolumn{3}{@{}l@{}}{\textbf{Two shared faults}} \\
\addlinespace[1pt]
S6 & NATS delivery failure\newline + etcd quorum loss & Restoring coordination alone leaves tasks blocked \\
\bottomrule
\end{tabularx}
\end{table}

\subsubsection{Baselines}
\label{sec:baselines}
The evaluation compares three groups of baselines. They use a fixed inspection order, diagnosis to guide a runbook, or an LLM to select repairs.

The first-in, first-out (FIFO) baseline, FIFO-Runbook, checks components in a fixed order and delivers the corresponding runbook action when the observed symptoms match its conditions. Impact-Runbook uses the same runbook and inspects components in descending order of how many pipelines depend on them.

BARO + Runbook detects change points using ingress latency and errors, then ranks likely root causes using component telemetry~\cite{pham2024baro}. Eadro + Runbook combines metrics, log events, and call observations to detect and localize anomalies in the service dependency graph~\cite{lee2023eadro}. Both invoke the same runbook as the fixed-order methods in the order provided by their diagnoses. Eadro is trained on telemetry from separate development episodes, and its parameters are frozen before the main evaluation.

Agentless first localizes the affected service and component, then constructs candidate repairs independently. It checks and selects candidates using the evidence already received and rechecks the service after delivery~\cite{xia2025agentless}. RepairAgent uses a finite-state machine to move among evidence collection, hypothesis updates, repair attempts, and verification as observations arrive~\cite{bouzenia2025repairagent}. SWE-Search uses Monte Carlo tree search to explore alternatives. It combines checks against received evidence with model-based assessments of candidates to select a repair within the available time~\cite{antoniades2025swesearch}.

STRATUS and ITBench-SRE-Agent adapt cloud incident response workflows to the shared maintenance environment. STRATUS separates diagnosis from mitigation, prepares rollback actions, and uses execution feedback to decide whether to roll back~\cite{chen2025stratus}. In ITBench-SRE-Agent, a diagnosis role submits its assessment and supporting evidence. The mitigation role checks the hypothesis, applies the repair, and rechecks the service~\cite{jha2025itbench}.

\subsubsection{Implementation Details}
\label{sec:implementation}
Within each configuration, all methods share the task arrival sequence, fault locations, and contact schedule. They also use the same maintenance interface to access raw observations, including ingress telemetry, and issue onboard actions. DistriMend and the five LLM baselines use Codex with \texttt{gpt-6.1-sol}, low reasoning effort, and the fast service tier requested. Each episode permits up to 32 model sessions for workflow stages. The target workload runs in CPU containers on an A100 server, and a separate host initiates the ground-side model interactions. Each episode includes a 60~s healthy warm-up, a 300~s post-fault evaluation, and 10~s for outstanding task deadlines. The same independent evaluator scores one valid run of each method per main configuration.

For the service progress recheck in Section~\ref{sec:service-recheck}, DistriMend queries the latest 3~s of ingress telemetry when at least 18~s remain in the ground contact window and at least 25~s remain in the repair budget. The commit-progress threshold in \eqref{eq:progress-recheck} is set to \(\eta=0.8\).

\begin{table*}[!t]
\caption{Overall service recovery by constellation size.}
\label{tab:overall}
\centering
\normalsize
\setlength{\tabcolsep}{3pt}
\renewcommand{\arraystretch}{1.13}
\newcommand{\overallmetrics}{%
  \shortstack{\textbf{Loss}\\(\%)} &
  \shortstack{\textbf{Time}\\(s)} &
  \makebox[\linewidth][c]{\shortstack{\textbf{Correct}\\\textbf{count}}}}
\begin{tabularx}{\textwidth}{@{}l
  *{2}{*{3}{>{\centering\arraybackslash}X}@{\hspace{9pt}}}
  *{3}{>{\centering\arraybackslash}X}@{\hspace{12pt}}
  *{3}{>{\centering\arraybackslash}X}@{}}
\toprule
\multirow{2}{*}{\textbf{Method}} &
\multicolumn{3}{c}{\textbf{8 Satellites}} &
\multicolumn{3}{c}{\textbf{16 Satellites}} &
\multicolumn{3}{c}{\textbf{32 Satellites}} &
\multicolumn{3}{c}{\textbf{Overall}} \\
\cmidrule(lr){2-4}\cmidrule(lr){5-7}\cmidrule(lr){8-10}\cmidrule(lr){11-13}
 & \overallmetrics & \overallmetrics & \overallmetrics & \overallmetrics \\
\midrule
\multicolumn{13}{@{}l@{}}{\textbf{Fixed-Order Runbooks}} \\
\addlinespace[1pt]
FIFO-Runbook & 21.36 & 153.39 & 9 & 19.15 & 154.72 & 9 & 18.05 & 155.17 & 9 & 19.52 & 154.43 & 27 \\
Impact-Runbook & 21.35 & 153.39 & 9 & 19.17 & 154.67 & 9 & 18.04 & 155.28 & 9 & 19.52 & 154.44 & 27 \\
\addlinespace[3pt]
\multicolumn{13}{@{}l@{}}{\textbf{Diagnosis-Guided Runbooks}} \\
\addlinespace[1pt]
BARO + Runbook & 21.49 & 154.67 & 9 & 19.18 & 154.89 & 9 & 18.03 & 154.78 & 9 & 19.57 & 154.78 & 27 \\
Eadro + Runbook & 21.38 & 153.94 & 9 & 19.17 & 154.94 & 9 & 18.01 & 155.28 & 9 & 19.52 & 154.72 & 27 \\
\addlinespace[3pt]
\multicolumn{13}{@{}l@{}}{\textbf{LLM-Based Repair}} \\
\addlinespace[1pt]
Agentless & 35.68 & 230.89 & 7 & 28.34 & 215.44 & 10 & 24.13 & 210.00 & 10 & 29.39 & 218.78 & 27 \\
RepairAgent & 11.55 & 80.50 & 15 & 12.55 & 126.83 & 12 & 12.55 & 128.83 & 12 & 12.21 & 112.06 & 39 \\
SWE-Search & 46.86 & 285.33 & 4 & 38.80 & 285.28 & 3 & 35.69 & 288.83 & 3 & 40.45 & 286.48 & 10 \\
STRATUS & 24.73 & 151.06 & 12 & 21.62 & 166.67 & 11 & 18.83 & 153.67 & 12 & 21.73 & 157.13 & 35 \\
ITBench-SRE-Agent & 24.30 & 147.78 & 12 & 20.61 & 149.50 & 12 & 18.64 & 150.83 & 12 & 21.18 & 149.37 & 36 \\
\midrule
\textbf{DistriMend} & \textbf{3.78} & \textbf{25.50} & \textbf{18} & \textbf{5.61} & \textbf{39.78} & \textbf{17} & \textbf{2.84} & \textbf{24.56} & \textbf{18} & \textbf{4.08} & \textbf{29.94} & \textbf{53} \\
\bottomrule
\end{tabularx}
\end{table*}

\subsubsection{Metrics and Aggregation}
\label{sec:metrics}
Recovery performance depends on how much service is lost after a fault, how soon stable operation resumes, and whether the system is correctly restored. We use cumulative service loss as the primary metric, alongside time to stable recovery and the number of correctly recovered configurations~\cite{beck2021transvis}.

We compute cumulative service loss \(L_\pi(H)\) using \eqref{eq:service-loss} with an evaluation horizon \(H=300\)~s and a relative deadline \(d_i=10\)~s. We write \(g_i\) for the task success indicator \(g_i^\pi\) under the policy being evaluated.

For time to stable recovery, let \(w=20\)~s and let \(q_p(t)\) be the fraction of tasks arriving on pipeline \(p\) in \([t,t+w)\) for which \(g_i=1\). If no task arrives on \(p\) in that interval, we set \(q_p(t)=0\). Starting at the fault, we check windows at 1~s intervals and look for the first full window in which every evaluated pipeline reaches 95\%. Its start defines the recovery time
\begin{equation}
\begin{split}
T_{\mathrm{stable}}=\min\bigl(
&\{\,t\in\{0,1,\ldots,H-w\}:\\
&\min_{p\in\mathcal P}q_p(t)\geq 0.95\,\}\cup\{H\}\bigr).
\end{split}
\label{eq:stable-recovery}
\end{equation}
Configurations that never meet this criterion within the evaluation horizon contribute \(H\) to the mean.

A configuration counts as correctly recovered if the required runtime state is consistent, committed outputs pass validation, each task has at most one persistent commit, and all pre-fault results are preserved. Every task arriving in the last 20~s must also return a correct result, and all pipelines must meet the stability threshold during that window. We count the configurations that pass all checks. Service loss and time to stable recovery are calculated for each configuration and averaged with equal weight over the configurations being reported.

\subsection{Overall Service Recovery}
\label{sec:overall}
This experiment compares DistriMend with nine baselines to assess whether it can reduce service loss and restore stable, correct execution across constellation sizes. The ten methods run on the same 54 configurations, with 18 per size covering all combinations of six fault scenarios and three contact timings. Table~\ref{tab:overall} groups methods by repair workflow and reports mean cumulative service loss, mean time to stable recovery, and correct recovery counts by size and overall.

Both fixed-order runbooks incur 19.52\% overall service loss and correctly recover 27 configurations each. Using BARO or Eadro to choose the inspection order yields losses of 19.57\% and 19.52\%, respectively, with 27 correct recoveries each. Both runbook groups take about 154~s to reach stable recovery, indicating a limited benefit from reordering inspections on these faults.

Among the five LLM baselines, STRATUS and ITBench-SRE-Agent correctly recover 35 and 36 configurations, respectively, with higher cumulative service loss than the runbooks. RepairAgent leads the baselines on all three aggregate measures, with 12.21\% loss, 112.06~s to stable recovery, and 39 correct recoveries.

DistriMend achieves 4.08\% overall loss and a mean time to stable recovery of 29.94~s, with 53 correct recoveries. It has the lowest loss and shortest recovery time at all three sizes. All 8- and 32-satellite configurations pass the correctness checks, as do 17 of the 18 configurations with 16 satellites. At the largest size, loss is 2.84\% and mean recovery time is 24.56~s.

Across all three constellation sizes, DistriMend restores stable service sooner and limits losses during recovery, with more configurations returning to correct operation.

\subsection{Service Loss by Fault Scenario}
\label{sec:fault-structure}
We examine how differences in service loss depend on the type of fault, including failures in individual stages and shared services. We group the runs from the overall comparison by the six fault scenarios in Table~\ref{tab:fault-scenarios}. Each scenario contains nine configurations spanning three constellation sizes and three contact timings. Table~\ref{tab:loss-by-fault} reports the equally weighted mean cumulative service loss within each scenario.

\begin{table}[!t]
\caption{Mean cumulative service loss by fault scenario.}
\label{tab:loss-by-fault}
\centering
\normalsize
\setlength{\tabcolsep}{2.4pt}
\renewcommand{\arraystretch}{1.09}
\begin{tabular*}{\columnwidth}{@{\extracolsep{\fill}}l*{6}{c}@{}}
\toprule
\multirow{2}{*}{\textbf{Method}} & \multicolumn{6}{c}{\textbf{Service loss (\%)}} \\
\cmidrule(l){2-7}
 & S1 & S2 & S3 & S4 & S5 & S6 \\
\midrule
\multicolumn{7}{@{}l}{\textbf{Fixed-Order Runbooks}} \\
FIFO-Runbook & \textbf{0.65} & 49.74 & \textbf{1.08} & 1.09 & 14.81 & 49.76 \\
Impact-Runbook & \textbf{0.65} & 49.74 & 1.09 & 1.07 & 14.78 & 49.79 \\
\addlinespace[2pt]
\multicolumn{7}{@{}l}{\textbf{Diagnosis-Guided Runbooks}} \\
BARO + Runbook & 0.71 & 49.76 & 1.19 & 1.16 & 14.82 & 49.76 \\
Eadro + Runbook & 0.67 & 49.75 & 1.12 & \textbf{1.00} & 14.80 & 49.77 \\
\addlinespace[2pt]
\multicolumn{7}{@{}l}{\textbf{LLM-Based Repair}} \\
Agentless & 18.80 & 33.44 & 30.70 & 34.83 & 21.16 & 37.39 \\
RepairAgent & 8.55 & 11.11 & 3.76 & 20.51 & 13.31 & 16.05 \\
SWE-Search & 23.63 & 49.74 & 47.49 & 44.50 & 27.56 & 49.76 \\
STRATUS & 13.46 & 25.22 & 24.57 & 24.55 & 15.62 & 26.96 \\
ITBench-SRE-Agent & 13.19 & 24.62 & 24.42 & 25.11 & 13.92 & 25.81 \\
\midrule
\textbf{DistriMend} & 1.67 & \textbf{4.89} & 2.92 & 2.05 & \textbf{1.89} & \textbf{11.05} \\
\bottomrule
\end{tabular*}
\end{table}

Both fixed-order runbooks hold loss to 0.65\% on S1, which contains only local entry faults. The diagnosis-guided runbooks also achieve low loss on S1, and Eadro + Runbook achieves the lowest loss on S4, which combines stale result state with a local fault. All four runbooks approach 50\% loss on the shared-queue scenarios S2 and S6. RepairAgent has the lowest loss among the LLM baselines for every scenario. Its losses on S2 and S6 are 11.11\% and 16.05\%, respectively.

DistriMend incurs slightly more loss than the best runbook on S1, S3, and S4. This may reflect the runbooks' ability to issue a predefined repair promptly when the observed symptoms match a rule. On S2, where the shared queue fails, and S5, which includes a checkpoint loading failure, it limits loss to 4.89\% and 1.89\%, respectively. S6, with both the queue and the coordination service disrupted, produces its highest loss at 11.05\%, the lowest among the methods on that scenario.

The reductions relative to the runbooks are concentrated in faults that affect task dispatch, checkpoint loading, or multiple shared dependencies. In these scenarios, selecting actions from current observations helps restore the full pipeline.

\subsection{Effect of Ground Contact Timing}
\label{sec:contact-timing}
This experiment examines how waiting for ground access or losing it during maintenance affects service recovery. We run S2, S3, and S6 on the 16-satellite cluster under early contact, late contact, a contact gap, and continuous contact. These three scenarios involve the queue or the coordination service. The continuous condition keeps ground access available throughout the post-fault evaluation. Table~\ref{tab:ground-contact-performance} reports mean service loss and mean time to stable recovery for each condition.

\begin{table*}[!t]
\caption{Service recovery under different ground contact conditions.}
\label{tab:ground-contact-performance}
\centering
\normalsize
\setlength{\tabcolsep}{3pt}
\renewcommand{\arraystretch}{1.12}
\begin{tabularx}{.90\textwidth}{@{}l
  *{3}{*{2}{>{\centering\arraybackslash}X}@{\hspace{8pt}}}
  *{2}{>{\centering\arraybackslash}X}@{}}
\toprule
\multirow{2}{*}{\textbf{Method}} &
\multicolumn{2}{c}{\textbf{Early contact}} &
\multicolumn{2}{c}{\textbf{Late contact}} &
\multicolumn{2}{c}{\textbf{Contact gap}} &
\multicolumn{2}{c}{\textbf{Continuous contact}} \\
\cmidrule(lr){2-3}\cmidrule(lr){4-5}\cmidrule(lr){6-7}\cmidrule(lr){8-9}
 & \textbf{Loss} (\%) & \textbf{Time} (s)
 & \textbf{Loss} (\%) & \textbf{Time} (s)
 & \textbf{Loss} (\%) & \textbf{Time} (s)
 & \textbf{Loss} (\%) & \textbf{Time} (s) \\
\midrule
\multicolumn{9}{@{}l@{}}{\textbf{Fixed-Order Runbooks}} \\
FIFO-Runbook & 33.15 & 200.00 & 33.18 & 200.00 & 34.27 & 207.33 & 33.14 & 200.00 \\
Impact-Runbook & 33.19 & 200.00 & 33.18 & 200.00 & 34.31 & 207.33 & 33.13 & 200.00 \\
\addlinespace[3pt]
\multicolumn{9}{@{}l@{}}{\textbf{Diagnosis-Guided Runbooks}} \\
BARO + Runbook & 33.17 & 200.00 & 33.18 & 200.00 & 34.31 & 207.67 & 33.16 & 200.00 \\
Eadro + Runbook & 33.18 & 200.00 & 33.16 & 200.00 & 34.27 & 207.33 & 33.16 & 200.00 \\
\addlinespace[3pt]
\multicolumn{9}{@{}l@{}}{\textbf{LLM-Based Repair}} \\
Agentless & 20.89 & 128.00 & 49.75 & 300.00 & 28.79 & 214.67 & 22.95 & 189.33 \\
RepairAgent & 4.85 & 32.33 & 18.66 & 115.00 & \textbf{7.66} & 49.33 & 4.19 & 29.33 \\
SWE-Search & 49.71 & 300.00 & 49.76 & 300.00 & 49.71 & 300.00 & 45.83 & 292.67 \\
STRATUS & 12.87 & 79.67 & 49.75 & 300.00 & 15.87 & 98.33 & 12.02 & 74.67 \\
ITBench-SRE-Agent & 10.91 & 66.67 & 49.79 & 300.00 & 14.32 & 88.00 & 10.82 & 67.00 \\
\midrule
\textbf{DistriMend} & \textbf{2.99} & \textbf{19.33} & \textbf{17.89} & \textbf{109.00} & 7.79 & \textbf{49.00} & \textbf{2.88} & \textbf{19.00} \\
\bottomrule
\end{tabularx}
\end{table*}

The fixed-order and diagnosis-guided runbooks vary little across these conditions. Their losses range from 33.13\% to 34.31\%, and all four have a mean recovery time of 200.00~s under continuous contact. A breakdown by fault scenario shows that S2 and S6 account for most of this loss. In both scenarios, the shared runbook leaves the queue delivery fault unresolved, so all four methods reach the 300~s scoring cap even with continuous ground access.

Late contact separates the LLM baselines more clearly. Agentless, STRATUS, and ITBench-SRE-Agent incur about 50\% loss and reach the 300~s scoring cap for time to stable recovery. RepairAgent has the lowest baseline loss in this condition at 18.66\%, with a mean recovery time of 115.00~s.

DistriMend has similar recovery times under early and continuous contact, at 19.33~s and 19.00~s, with losses of 2.99\% and 2.88\%, respectively. In the contact gap, it takes 49.00~s on average, 29.67~s longer than in early contact, matching the 30~s wait for the next window closely. Its 7.79\% loss is close to RepairAgent's 7.66\%.

Under late contact, DistriMend's mean recovery time increases to 109.00~s and its loss to 17.89\%, the lowest loss in that condition. In one S6 configuration, contact closes while a shared dependency still needs repair, leaving tasks blocked.

DistriMend makes rapid progress once contact becomes available in these scenarios. Sufficient contact after a fault helps it complete repairs involving multiple shared dependencies.

\subsection{Inter-Satellite Bandwidth and Spare Resources}
\label{sec:resource-limits}
\begin{figure}[!t]
\centering
\includegraphics[width=\columnwidth]{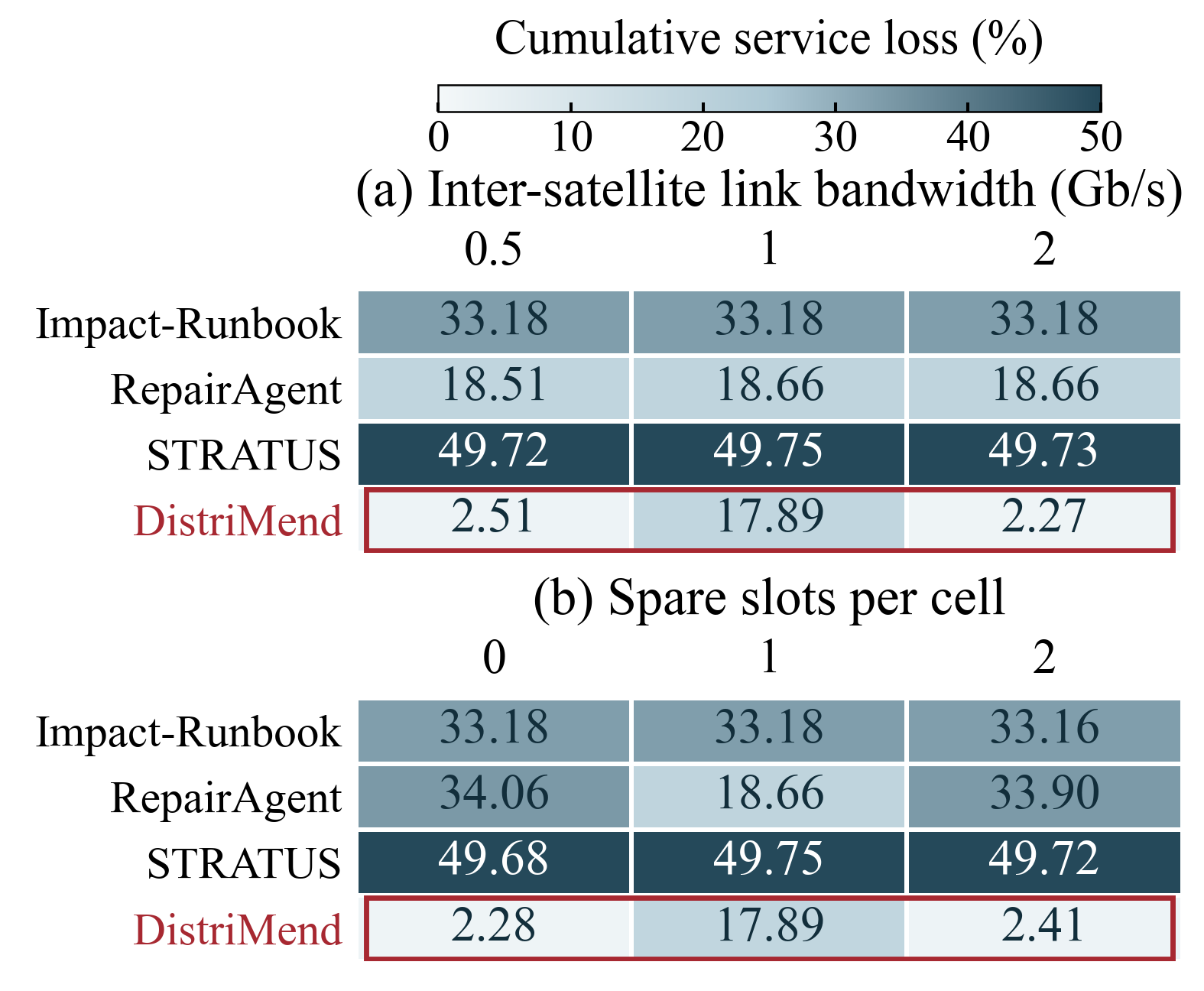}
\caption{Service loss under (a) different inter-satellite link bandwidths and (b) different spare slot budgets.}
\label{fig:resource-limits}
\end{figure}

We evaluate whether DistriMend maintains low service loss with restricted inter-satellite link bandwidth or fewer spare execution slots. We compare DistriMend with Impact-Runbook, RepairAgent, and STRATUS on S2, S3, and S6 in the 16-satellite cluster under late contact. Each sweep varies one resource and averages service loss over the three scenarios at each setting. Fig.~\ref{fig:resource-limits} presents the bandwidth sweep in panel (a) and the sweep of spare slots per compute cell in panel (b) on a common loss scale.

At 0.5~Gb/s, DistriMend incurs 2.51\% loss. RepairAgent, the best baseline at this point, incurs 18.51\%. With no spare slots, DistriMend incurs 2.28\%, compared with 33.18\% for Impact-Runbook, the best baseline at that point. DistriMend has the lowest loss at every measured point in both sweeps.

The 1~Gb/s and one-spare-slot conditions share the same three runs, including the late-contact S6 run that did not recover. Both conditions yield 17.89\% loss for DistriMend. The results at the lowest bandwidth and with no spare slots show that DistriMend can restore service with limited inter-satellite bandwidth and the existing compute resources in the short-contact scenarios tested.

\subsection{Offered Load and Fault Count}
\label{sec:offered-load-fault-count}
\begin{figure*}[!t]
\centering
\includegraphics[width=\textwidth]{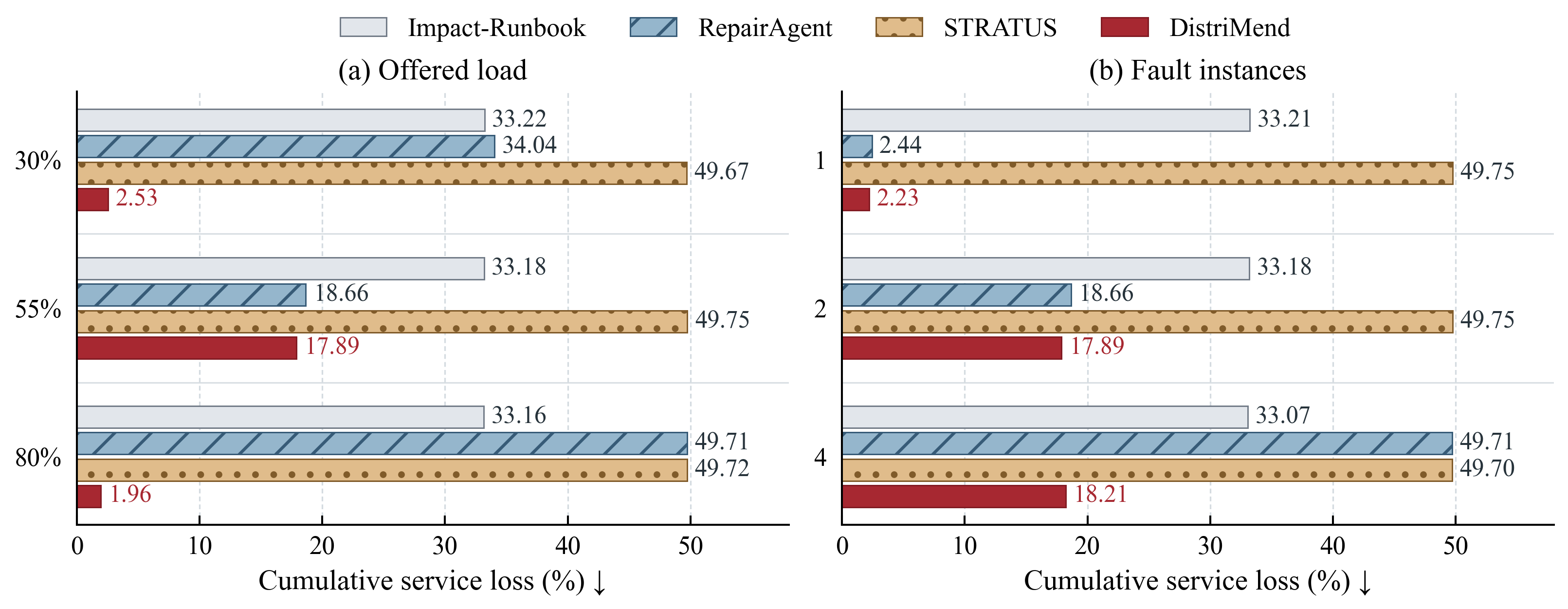}
\caption{Service loss under (a) offered loads relative to the healthy reference rate and (b) different numbers of fault instances.}
\label{fig:operating-load}
\end{figure*}

This experiment examines how offered load and fault count affect service loss during a short ground contact window. We use the constellation, contact condition, fault scenarios, and baselines from Section~\ref{sec:resource-limits} and vary one factor at a time, keeping the other at its nominal value. Fig.~\ref{fig:operating-load}(a) compares offered loads of 30\%, 55\%, and 80\% of the calibrated healthy rate, and panel (b) compares one, two, and four fault instances on the same loss scale.

DistriMend achieves the lowest loss at all three load levels. Its mean loss peaks at 17.89\% under 55\% offered load. Breaking down the loss across the three fault scenarios at this load shows that most of it comes from S6, where the service remains blocked after ground contact ends. At the highest tested load of 80\%, DistriMend incurs 1.96\% loss, compared with 49.71\% for RepairAgent.

With one fault instance, DistriMend and RepairAgent have similar losses. With four, DistriMend incurs 18.21\% loss, RepairAgent reaches 49.71\%, and the other two baselines also incur more loss than DistriMend. Under the short-contact conditions tested, DistriMend maintains low loss at the highest offered load and limits the disruption when several faults require attention.

\subsection{Recovery Across Distributed Workloads}
\label{sec:matched-workloads}
We evaluate whether the same repair workflow can restore services with sequential and parallel task dependencies. Pipelined inference (W1) executes stages in sequence, and the sharded workload (W2) aggregates results from parallel stages before committing. We match the workloads on S1, S2, and S6 under three intermittent-contact conditions in the 16-satellite cluster, yielding nine configurations per workload. Both use the same maintenance interface and evaluation metrics. Table~\ref{tab:matched-workloads} reports service loss, time to stable recovery, and the number of correct recoveries (Rec.) for each workload.

\begin{table}[!t]
\caption{Service recovery across matched workloads.}
\label{tab:matched-workloads}
\centering
\normalsize
\setlength{\tabcolsep}{1.5pt}
\renewcommand{\arraystretch}{1.16}
\newcommand{\workloadmetrics}{%
  \shortstack{\textbf{Loss}\\(\%)} &
  \shortstack{\textbf{Time}\\(s)} &
  \shortstack{\textbf{Rec.}\\\phantom{(s)}}}
\begin{tabular*}{\columnwidth}{@{\extracolsep{\fill}}l@{\hspace{6pt}}
  c@{\hspace{6pt}}c@{\hspace{1pt}}c@{\hspace{6pt}}
  c@{\hspace{6pt}}c@{\hspace{1pt}}c@{}}
\toprule
\multirow{2}{*}{\textbf{Method}} &
\multicolumn{3}{c}{\textbf{Transformer (W1)}} &
\multicolumn{3}{c@{}}{\textbf{Sharded (W2)}} \\
\cmidrule(lr){2-4}\cmidrule(lr){5-7}
 & \workloadmetrics & \workloadmetrics \\
\midrule
\multicolumn{7}{@{}l@{}}{\textbf{Fixed-Order Runbooks}} \\
FIFO-Runbook & 33.36 & 202.33 & 3 & 33.36 & 202.33 & 3 \\
Impact-Runbook & 33.37 & 202.22 & 3 & 33.36 & 202.22 & 3 \\
\addlinespace[3pt]
\multicolumn{7}{@{}l@{}}{\textbf{Diagnosis-Guided Runbooks}} \\
BARO + Runbook & 33.37 & 202.44 & 3 & 33.38 & 202.44 & 3 \\
Eadro + Runbook & 33.36 & 202.33 & 3 & 33.35 & 202.33 & 3 \\
\addlinespace[3pt]
\multicolumn{7}{@{}l@{}}{\textbf{LLM-Based Repair}} \\
Agentless & 29.37 & 230.22 & 4 & 31.37 & 240.11 & 3 \\
RepairAgent & 12.36 & 127.67 & 6 & 16.63 & 129.33 & 6 \\
SWE-Search & 39.88 & 287.44 & 1 & 39.86 & 280.33 & 2 \\
STRATUS & 21.54 & 154.44 & 6 & 20.84 & 149.78 & 6 \\
ITBench-SRE-Agent & 20.77 & 148.67 & 6 & 20.74 & 148.44 & 6 \\
\midrule
\textbf{DistriMend} & \textbf{9.04} & \textbf{59.22} & \textbf{8} & \textbf{3.90} & \textbf{28.22} & \textbf{9} \\
\bottomrule
\end{tabular*}
\end{table}

The two groups of runbooks perform similarly across workloads. All four correctly recover three configurations on each workload and lose about one-third of the tasks.

Among the LLM baselines, RepairAgent, STRATUS, and ITBench-SRE-Agent each correctly recover six configurations on each workload. RepairAgent has the lowest baseline loss and recovery time for both workloads and takes 127.67~s on W1 and 129.33~s on W2 on average.

On W1, DistriMend reaches stable recovery in 59.22~s, incurs 9.04\% loss, and correctly recovers eight configurations. On W2, it reaches stable recovery in 28.22~s, incurs 3.90\% loss, and correctly recovers all nine. It achieves the lowest loss and time to stable recovery on both workloads, allowing tasks to resume correct commits sooner in both sequential and parallel execution graphs.

\subsection{Effect of Dependency Organization}
\label{sec:dependency-ablation}
This experiment isolates the effect of organizing evidence and repair scope around task dependencies on service recovery. We compare DistriMend with a variant without dependency organization on 12 matched development configurations in the 16-satellite cluster, covering S2, S3, S4, and S6 under three intermittent-contact conditions. The variant determines repair scope from raw observations and omits automatic dependency-guided evidence collection, evidence grouping, and repair-scope checks. Both variants use the same model and maintenance interface and issue actions individually from the ground. Table~\ref{tab:dependency-ablation} compares cumulative service loss, time to stable recovery, and correct recovery counts.

\begin{table}[!t]
\caption{Effect of dependency organization on service recovery.}
\label{tab:dependency-ablation}
\centering
\normalsize
\setlength{\tabcolsep}{3pt}
\renewcommand{\arraystretch}{1.16}
\renewcommand{\tabularxcolumn}[1]{m{#1}}
\begin{tabularx}{\columnwidth}{@{}>{\raggedright\arraybackslash}X
  *{3}{>{\centering\arraybackslash}m{.18\columnwidth}}@{}}
\toprule
\textbf{Method} & \shortstack{\textbf{Loss}\\(\%)} &
  \shortstack{\textbf{Recovery}\\\textbf{time} (s)} &
  \shortstack{\textbf{Correct}\\\textbf{recoveries}} \\
\midrule
Without Dependency Organization & 9.15 & 58.08 & \textbf{11} \\
\addlinespace[2pt]
\textbf{DistriMend} & \textbf{7.47} & \textbf{47.83} & \textbf{11} \\
\bottomrule
\end{tabularx}
\end{table}

Both variants correctly recover 11 configurations. Dependency organization reduces mean time to stable recovery from 58.08~s to 47.83~s and cumulative service loss from 9.15\% to 7.47\%. In these matched configurations, the gain comes from restoring sustained service sooner, which lets more tasks complete during recovery.

\subsection{Case Study}
\label{sec:contact-case}
\begin{figure*}[!t]
\centering
\includegraphics[width=\textwidth]{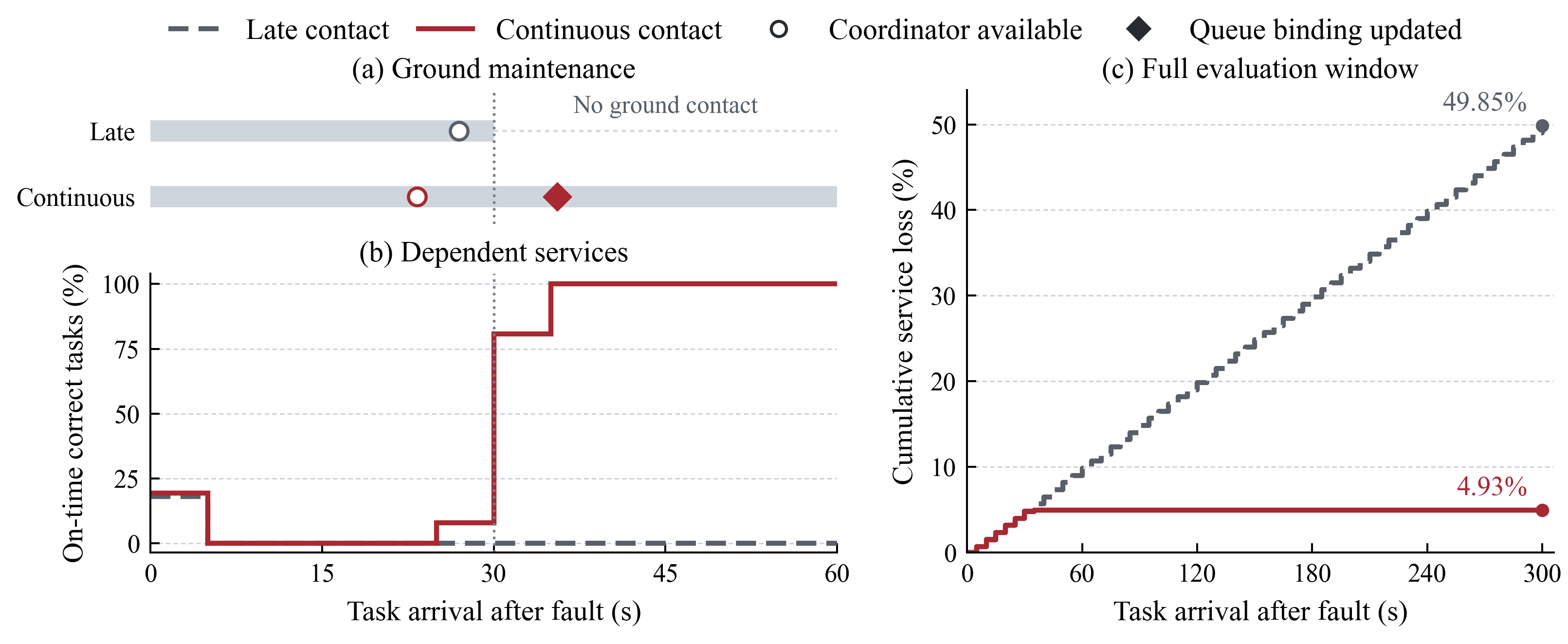}
\caption{Ground maintenance and service recovery with DistriMend in a 16-satellite S6 case.}
\label{fig:contact-case}
\end{figure*}

This case illustrates how a contact cutoff affects the repair of shared dependencies and the tasks that need them. We compare two DistriMend runs with identical task arrivals in the 16-satellite S6 configuration, where both the queue and the coordination service are faulty. The late-contact run loses ground access 30~s after the fault, and the continuous-contact run retains access throughout the evaluation. In Fig.~\ref{fig:contact-case}, dashed and solid curves denote late and continuous contact, respectively. Panel (a) shows contact intervals as bars, the earliest successful coordinator probe as a hollow circle, and the successful queue binding update receipt as a diamond. Panel (b) uses the same 0--60~s timeline and groups on-time, correct task outcomes by 5~s arrival batch. Panel (c) tracks cumulative service loss over 300~s.

The ground observes a successful coordinator probe within 30~s in both runs. Under late contact, the result arrives at about 27~s and the window then closes. No successful queue binding receipt appears during the run. Under continuous contact, the ground receives the queue binding receipt at about 35.5~s. All requests arriving between 35 and 40~s in panel (b) complete correctly and on time under continuous contact. Under late contact, none of the requests in that batch or the subsequent displayed batches do so.

The difference accumulates over the full horizon in panel (c). Under continuous contact, cumulative service loss levels off at 4.93\% after recovery. Under late contact, it continues to rise and reaches 49.85\%. Restoring the coordination service removes one blocker. The longer contact allows DistriMend to deliver the queue repair as well, restoring the tasks that depend on both services.

\subsection{Runtime Cost}
\label{sec:runtime-cost}
We measure the ground processing time and onboard resources used during service recovery across the 54 configurations in the overall comparison. Ground controller time includes model session time, which covers tool interactions. Onboard measurements cover both workload execution and maintenance. Table~\ref{tab:runtime-cost} reports mean controller time (Ctrl.), model session time, CPU time, peak random-access memory usage (RAM), and transmitted network traffic (TX) for each method, with a dash marking methods that make no model calls.

\begin{table}[!t]
\caption{Ground runtime and onboard resource use.}
\label{tab:runtime-cost}
\centering
\normalsize
\setlength{\tabcolsep}{2pt}
\renewcommand{\arraystretch}{1.09}
\begin{tabular*}{\columnwidth}{@{\extracolsep{\fill}}l*{5}{c}@{}}
\toprule
\multirow{2}{*}{\textbf{Method}} & \multicolumn{2}{c}{\textbf{Ground}} & \multicolumn{3}{c}{\textbf{Onboard}} \\
\cmidrule(lr){2-3}\cmidrule(l){4-6}
 & \shortstack{\textbf{Ctrl.}\\(s)} & \shortstack{\textbf{Model}\\(s)} & \shortstack{\textbf{CPU}\\(CPU-s)} & \shortstack{\textbf{RAM}\\(GiB)} & \shortstack{\textbf{TX}\\(GiB)} \\
\midrule
\multicolumn{6}{@{}l}{\textbf{Fixed-Order Runbooks}} \\
FIFO-Runbook & 4.03 & --- & 213.50 & 11.54 & 1.35 \\
Impact-Runbook & 4.04 & --- & 214.28 & 11.52 & 1.35 \\
\addlinespace[2pt]
\multicolumn{6}{@{}l}{\textbf{Diagnosis-Guided Runbooks}} \\
BARO + Runbook & 6.56 & --- & 210.88 & 11.45 & 1.35 \\
Eadro + Runbook & 5.34 & --- & 212.81 & 11.47 & 1.35 \\
\addlinespace[2pt]
\multicolumn{6}{@{}l}{\textbf{LLM-Based Repair}} \\
Agentless & 142.50 & 141.28 & 286.25 & 11.38 & 1.41 \\
RepairAgent & 46.53 & 46.28 & 267.20 & 11.50 & 1.51 \\
SWE-Search & 251.29 & 248.41 & 292.54 & 11.41 & 1.30 \\
STRATUS & 81.25 & 80.66 & 264.34 & 11.58 & 1.43 \\
ITBench-SRE-Agent & 80.27 & 79.72 & 265.81 & 11.59 & 1.42 \\
\midrule
\textbf{DistriMend} & 39.58 & 39.13 & 241.33 & 8.18 & 1.53 \\
\bottomrule
\end{tabular*}
\end{table}

The fixed-order runbooks average about 4~s of controller time. Diagnosis-guided runbooks require 5.34--6.56~s. Each runbook correctly restores 27 configurations, as reported in Table~\ref{tab:overall}. The five LLM baselines range from 46.53~s for RepairAgent to 251.29~s for SWE-Search.

DistriMend averages 39.58~s of controller time, of which 39.13~s is model session time. Its mean onboard peak memory is 8.18~GiB, the lowest among the methods, and its CPU time is lower than that of all five LLM baselines. DistriMend sends the most traffic, averaging 1.53~GiB compared with 1.51~GiB for RepairAgent.

Together with the recovery results, these measurements show that DistriMend completes more correct recoveries with less ground controller time than the LLM baselines, with a trade-off between lower onboard peak memory and higher network traffic.

\section{Conclusion}
\label{sec:conclusion}
We formulated runtime repair for distributed computing services in orbit as an online decision problem that minimizes cumulative service loss under intermittent ground contact and onboard resource constraints. DistriMend traces stalled tasks to the compute stages and shared services they depend on, helping the ground agent use limited contact time to gather relevant evidence and deliver repairs that can restore progress. Delivered actions can proceed onboard between contacts, and subsequent task progress directs follow-up repair to pipelines that remain blocked. DistriMend achieved the lowest mean cumulative service loss at all three evaluated constellation sizes. Its mean time to stable recovery was less than half that of RepairAgent on both pipelined inference and sharded computation. The paired contact case showed that restoring the shared queue after coordination recovered allowed dependent tasks to resume on-time completion. These results show how coordinating ground decisions with onboard execution can restore end-to-end task progress under intermittent ground access. Future work will investigate recursive self-improvement (RSI) for the ground agent, using verified outcomes from prior incidents to refine which evidence it requests and which repairs it prioritizes.

\bibliographystyle{IEEEtran}
\bibliography{ref}
\end{document}